\pdfoutput=1
\documentclass[11pt,a4paper]{article}

\usepackage[T1]{fontenc}
\usepackage[utf8]{inputenc}
\usepackage{lmodern}
\usepackage[english]{babel}
\usepackage[a4paper,margin=2.5cm]{geometry}
\usepackage{microtype}
\usepackage{amsmath,amssymb,amsthm,mathtools}
\usepackage{csquotes}
\usepackage{booktabs,tabularx,array}
\usepackage{enumitem}
\usepackage{pgfplots}
\pgfplotsset{compat=1.17}
\usepackage[hidelinks]{hyperref}

\newtheorem{theorem}{Theorem}
\newtheorem{proposition}[theorem]{Proposition}
\newtheorem{lemma}[theorem]{Lemma}
\newtheorem{corollary}[theorem]{Corollary}
\theoremstyle{definition}
\newtheorem{definition}[theorem]{Definition}
\newtheorem{example}[theorem]{Example}
\theoremstyle{remark}
\newtheorem{remark}[theorem]{Remark}

\newcommand{\Prob}{\mathbb{P}}
\newcommand{\F}{\mathcal{F}}
\newcommand{\B}{\mathcal{B}}
\newcommand{\N}{\mathbb{N}}
\newcommand{\R}{\mathbb{R}}
\newcommand{\Z}{\mathbb{Z}}
\newcommand{\ind}{\mathbf{1}}
\newcommand{\pct}{\,\%}

\title{\textbf{Probability is not a percentage:}\\[0.3em]
\large measure, value and representation in probability models}
\author{Felipe Ricardo Santos de Gusmão\textsuperscript{1}\and
Pâmella Bezerra Cavalcanti Teixeira\textsuperscript{2}\and
Ânttony Teixeira de Oliveira\textsuperscript{1,3}\\[0.6em]
\small \textsuperscript{1}Institute of Mathematics, Statistics and Physics (IMEF), Federal University of Rio Grande (FURG)\\
\small \textsuperscript{2}Center for Computational Sciences (C3), Federal University of Rio Grande (FURG)\\
\small \textsuperscript{3}Undergraduate student, B.Sc.\ in Applied Mathematics, IMEF--FURG, Rio Grande, RS, Brazil}
\date{}

\begin{document}
\maketitle

\begin{abstract}
\noindent Writing a probability as a percentage specifies its numerical value. What further assumptions allow that value to be read as a fraction of a count, a length, or some other quantity fixed in advance? We separate three questions that school practice tends to merge. First, every normalized finite measure is a probability and every probability is trivially a proportion of itself, so the substantive claim concerns a reference measure fixed before the law: for such a reference of finite positive mass, proportionality on all events is equivalent to absolute continuity with an almost everywhere constant density, whereas agreement on a single event is much weaker. Second, limits of finite proportions, such as asymptotic density on the positive integers, are finitely but not countably additive and do not extend to countably additive probabilities. Third, representing an event as a union of one hundred equiprobable parts depends both on its probability and on the chosen sample space: it fails in the two-point model of a coin toss and holds when the same toss is represented through a uniform random variable. We also show that relative changes of probabilities, unlike absolute changes and odds ratios, depend on which of an event and its complement is named. A weighted urn, a non-uniform continuous law and a confidence-interval example illustrate these distinctions. We derive writing recommendations and tasks for teacher education, and identify questions for empirical study.


\end{abstract}

\section{Introduction}

A probability can be reported as a percentage, as in a forecast giving a 30\pct\ chance of rain, or in the statement that a fair coin lands heads with probability 50\pct. Since $\tfrac12=0.5=50\pct$, the practice is arithmetically sound. This essay asks what else such a statement is taken to say. In school use, a percentage is usually a part of a whole: 30\pct\ \emph{of the students}, 20\pct\ \emph{of the price}. Read in that way, \enquote{the probability is 50\pct} invites the question \enquote{50\pct\ \emph{of what}?}, and the answer depends on assumptions that are rarely stated.

The sentence \enquote{probability is not a percentage} therefore has a false reading and a true one. The false reading is that writing $\Prob(A)=50\pct$ would be an arithmetical error: by international convention the symbol $\%$ denotes the number $0.01$ \cite{bipm,nist811}, so $\Prob(A)=50\pct$ and $\Prob(A)=0.5$ are the same proposition. The true reading is that knowing $\Prob(A)$ does not, by itself, tell us whether that value is the fraction of balls, of length, or of some other quantity chosen beforehand. We make this precise by separating three questions: \emph{what is the value of the probability; relative to which quantity, if any, is it a proportion; and in which sample space, if any, can the event be divided into equiprobable hundredths?}

We state the thesis in five claims.
\begin{enumerate}[label=\textbf{(T\arabic*)},leftmargin=3em]
\item \emph{Type.} The probability measure $\Prob\colon\F\to[0,1]$ is a function on events; a percentage, in the notational sense, is a way of writing real numbers. Saying that \enquote{probability is a percentage} confuses a function with the writing of one of its values (\S\ref{sec:niveis}).
\item \emph{Proportion relative to a fixed reference.} Every normalized finite measure is a probability and every probability is a proportion of itself (Proposition~\ref{prop:trivial}), so the claim has content only for a reference measure $\nu$ fixed independently of $\Prob$. For such a $\nu$ of finite positive mass, $\Prob$ coincides with the $\nu$-proportion on all events if and only if $d\Prob/d\nu$ is constant; agreement on one event is much weaker; and counting measure on a countably infinite set or Lebesgue measure on $\R$ admits no proportional probability (\S\ref{sec:proporcao}).
\item \emph{Limits of proportions.} The \enquote{percentage of cases} in an infinite population, defined as a limit of finite proportions, is finitely but not countably additive, and it does not extend to a countably additive probability (\S\ref{sec:densidade}).
\item \emph{Hundredths.} The literal reading \enquote{so many equiprobable parts out of a hundred} requires $100\,\Prob(A)$ to be an integer and requires a sample space without atoms larger than $1/100$. It is a property of the chosen representation of an experiment, not of the experiment alone (\S\ref{sec:centesimal}).
\item \emph{Operations.} Relative percentage changes of probabilities depend on which of an event and its complement is named, whereas absolute changes and odds ratios transform in a fixed way under complementation (\S\ref{sec:operacoes}).
\end{enumerate}

\paragraph{Scope.} The thesis is conceptual and mathematical. We do not claim that percentage notation by itself causes learning difficulties, nor that decimal notation is didactically superior; these are empirical hypotheses, discussed in \S\ref{sec:ensino}. Nor do we deny the legitimacy of $\Prob(A)=50\pct$ as a numerical equality. What we show is that the step from \enquote{the value of $\Prob(A)$ may be written as 50\pct} to \enquote{$A$ is 50 parts in a hundred of some specified whole} requires hypotheses that must be stated, and that fail in standard models.

\paragraph{Method and contribution.} The paper is a theoretical essay at the interface between mathematical foundations and statistics education. It combines formal definitions, theorems with complete proofs and examples, and engages with research on the meanings of probability \cite{batanero2005,batanero2016,batanero2025}, on registers of semiotic representation \cite{duval}, and on the understanding of percentages and of single-event probabilities \cite{parker,gigerenzer2005}. The mathematical tools are standard: the Radon--Nikodym theorem and Dynkin's $\pi$--$\lambda$ theorem \cite{billingsley}, Sierpiński's lemma on atomless measures \cite{sierpinski}, and elementary properties of asymptotic density \cite{niven} and of finitely additive measures \cite{raorao}. We claim no new theorem of probability theory. The contribution lies in the articulation of the three questions above, in counterexamples that separate them, and in tasks for teacher education that make them distinguishable.

\section{Two senses of \enquote{percent}}\label{sec:sentidos}

\subsection{The notational sense}

\begin{definition}[Percent as notation]\label{def:notacional}
For $r\in\R$, the expression $r\pct$ denotes the real number $r\cdot\tfrac{1}{100}$.
\end{definition}

This is the usage endorsed by the International System of Units, in which $\%$ is admitted as a symbol for the number $0.01$ when expressing values of dimensionless quantities \cite{bipm,nist811}. In this sense, $\%$ adds no information to the number: for every event $A$,
\begin{equation}\label{eq:notacional}
\Prob(A) = 0.73 \iff \Prob(A) = 73\pct, \qquad \Prob(\Omega) = 1 = 100\pct .
\end{equation}
A different operation is to replace the measure: $Q(A)\coloneqq 100\,\Prob(A)$ defines a finite measure with $Q(\Omega)=100$, which is not a probability measure. Writing $\Prob(A)=73\pct$ leaves $\Prob$ unchanged; defining $Q$ does not.

\subsection{The relational sense}

In school mathematics, percent is presented not as notation but as a part--whole relation: \enquote{30\pct\ of the students}, \enquote{20\pct\ of the price}, \enquote{half of the cake}. In an extensive review, Parker and Leinhardt \cite{parker} discuss the many uses of percent, its extreme concision, and the way its referents often disappear from the expression. This observation can be formalized.

\begin{definition}[Relational percentage]\label{def:relacional}
Let $(\Omega,\F)$ be a measurable space and $\nu$ a measure on $\F$ with $0<\nu(\Omega)<\infty$, representing a \emph{reference magnitude} (count, length, area, mass, time). The \emph{proportion of $A\in\F$ relative to $\nu$} is
\[
R_\nu(A) \coloneqq \frac{\nu(A)}{\nu(\Omega)} .
\]
The statement \enquote{$A$ corresponds to $x\pct$ of $\nu$} means $R_\nu(A)=x\pct$.
\end{definition}

As set functions, relational percentages and probabilities are the same objects.

\begin{proposition}[Ratios are probabilities, and conversely]\label{prop:trivial}
Fix a measurable space $(\Omega,\F)$. Then
\[
\{R_\nu : \nu \text{ a measure on } \F,\ 0<\nu(\Omega)<\infty\} = \{\Prob : \Prob \text{ a probability measure on } \F\}.
\]
\end{proposition}
\begin{proof}
$R_\nu$ is nonnegative, countably additive because $\nu$ is, and $R_\nu(\Omega)=1$. Conversely, a probability $\Prob$ satisfies $\Prob=R_\Prob$.
\end{proof}

Proposition~\ref{prop:trivial} shows that the question \enquote{is a probability a percentage of something?} has a trivial affirmative answer: $\Prob(A)$ is always the fraction of the probability mass carried by $A$. The question acquires content only when the reference $\nu$ is \emph{fixed in advance and independently of} $\Prob$, as when one counts possible outcomes, measures the length of an interval or the area of a region, or uses the fraction of a day. This independence is a modelling criterion, not a property of the measures: equality of $\Prob$ and $R_\nu$ does not record how $\nu$ was chosen. It is this reading that school practice invokes when it justifies \enquote{50\pct} by \enquote{one favourable case out of two possible ones}, and it is the reading examined in \S\ref{sec:proporcao}.

\subsection{Same reference, different senses}

The distinction between the two senses can be compared with Frege's distinction between \emph{sense} and \emph{reference} \cite{frege}: \enquote{$0.5$}, \enquote{$1/2$} and \enquote{$50\pct$} have the same reference, the real number $\tfrac12$, but different modes of presentation. The percentage mode of presentation suggests a part--whole structure with one hundred parts, that is, a reference magnitude. When members of the public in several cities were asked what \enquote{a 30\pct\ chance of rain tomorrow} means, a substantial share answered in terms of time or area, for instance that it will rain 30\pct\ of the time or over 30\pct\ of the region \cite{gigerenzer2005}. The authors attribute the confusion to the absence of an explicit reference class, a problem with its own philosophical formulation \cite{hajek}. We do not attribute these readings causally to the $\%$ sign; that study does not isolate an effect of percentage notation. We note only that the percentage form is compatible with such readings and does not block them, whereas specifying $\Prob$ as a measure on a stated space makes them statable and refutable.

\section{Measure, value and representation}\label{sec:niveis}

Let $(\Omega,\F,\Prob)$ be a probability space: $\F$ is a $\sigma$-algebra of subsets of $\Omega$ and $\Prob\colon\F\to[0,1]$ satisfies $\Prob(\Omega)=1$ and $\Prob\big(\bigcup_n A_n\big)=\sum_n\Prob(A_n)$ for every sequence of pairwise disjoint events \cite{kolmogorov}. Three entities must be distinguished:
\begin{equation}\label{eq:niveis}
\underbrace{\Prob\in[0,1]^{\F}}_{\text{measure: function on events}}
\qquad
\underbrace{\Prob(A)\in[0,1]}_{\text{value of the measure at }A}
\qquad
\underbrace{\tfrac12 = 0.5 = 50\pct}_{\text{representations of a number}} .
\end{equation}
The step from $\Prob$ to $\Prob(A)$ is the evaluation of a function; the step from $0.5$ to $50\pct$ is the replacement of one notation by another. Treating the first entity as if it were the third is, by analogy with Ryle \cite{ryle}, a category mistake: an object is credited with the logical properties of an object of a different type. A measure can be added to another measure, restricted, conditioned, integrated against and compared on all events; none of this makes sense for a decimal or percentage numeral.

The sentence \enquote{the probability of $A$ is 50\pct} is therefore correct when \enquote{the probability of $A$} designates the value $\Prob(A)$. The difficulty arises when equality of the value is used to conclude something about the function $\Prob$ or about the random mechanism. Agreement on one event need not identify the underlying probability measure.

\begin{proposition}[Pointwise coincidence is not identity]\label{prop:pontual}
There exist probability measures $\Prob_1\neq\Prob_2$ on the same $\sigma$-algebra and an event $A$ with $\Prob_1(A)=\Prob_2(A)=\tfrac12$.
\end{proposition}
\begin{proof}
On $\Omega=\{1,2,3,4\}$, $\F=2^\Omega$, let $\Prob_1(\{i\})=\tfrac14$ for all $i$, and let $\Prob_2$ have masses $(\tfrac25,\tfrac1{10},\tfrac1{10},\tfrac25)$. For $A=\{1,2\}$, $\Prob_1(A)=\Prob_2(A)=\tfrac12$, but $\Prob_1(\{1\})=\tfrac14\neq\tfrac25=\Prob_2(\{1\})$.
\end{proof}

The $\sigma$-algebra matters here: on $\sigma(A)=\{\varnothing,A,A^c,\Omega\}$ the value $\Prob(A)$ determines the whole law. The proposition says that on a richer $\sigma$-algebra it does not.

Two further distinctions complete the picture. First, between the value of the measure and the \emph{occurrence} of the event: occurrence is described by the indicator variable $\ind_A(\omega)\in\{0,1\}$, with $\mathbb{E}_\Prob[\ind_A]=\Prob(A)$. Thus $\Prob(A)=0.5$ does not mean that \enquote{half of the event occurs}; in a realization, $A$ either occurs or does not. Second, between functional roles of a single expression: if $X_1,\dots,X_n$ are i.i.d.\ $N(\mu,\sigma^2)$ with $\sigma>0$, the expression $f_\theta(\mathbf x)=(2\pi\sigma^2)^{-n/2}\exp\!\big[-\tfrac{1}{2\sigma^2}\sum_i(x_i-\mu)^2\big]$ is a density in $\mathbf x$ when $\theta=(\mu,\sigma^2)$ is fixed, and is the likelihood function $L_{\mathbf x}(\theta)$ when the sample $\mathbf x$ is fixed; the numerical equality $L_{\mathbf x}(\theta)=f_\theta(\mathbf x)$ does not make $L_{\mathbf x}$ a density in $\theta$. In both cases, equality of a number does not identify the objects it refers to.

\section{When is a probability a percentage of a fixed reference?}\label{sec:proporcao}

\subsection{Characterization}

\begin{definition}\label{def:proporcional}
Let $\nu$ be a $\sigma$-finite measure on $(\Omega,\F)$ with $\nu(\Omega)>0$, fixed independently of $\Prob$. We say that $\Prob$ is \emph{$\nu$-proportional} if $\nu(\Omega)<\infty$ and $\Prob(A)=R_\nu(A)$ for every $A\in\F$.
\end{definition}

Being $\nu$-proportional is exactly what is claimed when one says that the probability of \emph{any} event is \enquote{the percentage of $\nu$} that it occupies: the percentage of cases ($\nu$ = counting measure), of length ($\nu$ = Lebesgue measure), of area, and so on.

\begin{theorem}[Probability as proportion]\label{teo:rn}
Let $\nu$ be a $\sigma$-finite measure on $(\Omega,\F)$ with $\nu(\Omega)>0$ and let $\Prob$ be a probability measure on $(\Omega,\F)$. The following are equivalent:
\begin{enumerate}[label=(\alph*)]
\item $\Prob$ is $\nu$-proportional;
\item $\Prob\ll\nu$ and the Radon--Nikodym derivative $d\Prob/d\nu$ is $\nu$-almost everywhere equal to a constant.
\end{enumerate}
In that case the constant is $1/\nu(\Omega)$. In particular, if $\nu(\Omega)=\infty$, no probability measure is $\nu$-proportional.
\end{theorem}
\begin{proof}
(a)$\Rightarrow$(b): if $\Prob=\nu/\nu(\Omega)$, then $\nu(A)=0$ implies $\Prob(A)=0$, so $\Prob\ll\nu$, and the constant function $c=1/\nu(\Omega)$ satisfies $\Prob(A)=\int_A c\,d\nu$ for all $A$. By the $\nu$-a.e.\ uniqueness of the Radon--Nikodym derivative \cite[Thm.~32.2]{billingsley}, $d\Prob/d\nu=c$ $\nu$-a.e.

(b)$\Rightarrow$(a): suppose $d\Prob/d\nu=c$ $\nu$-a.e., with $c\in[0,\infty)$. Then $\Prob(A)=\int_A c\,d\nu=c\,\nu(A)$ for all $A\in\F$, and in particular $1=\Prob(\Omega)=\int_\Omega c\,d\nu$. The value $c=0$ would give $\int_\Omega c\,d\nu=0$, so $c>0$, and then $\nu(\Omega)=1/c<\infty$ and $\Prob(A)=\nu(A)/\nu(\Omega)$. If $\nu(\Omega)=\infty$, the integral $\int_\Omega c\,d\nu$ equals $0$ for $c=0$ and $\infty$ for $c>0$, so it cannot equal $1$.
\end{proof}

The theorem turns the question \enquote{the probability is a percentage of what?} into a checkable condition: the density of the law with respect to the chosen reference must be constant. It characterizes an identity on \emph{all} events. The classical school cases are exactly the cases where it holds.

\begin{corollary}[Laplace and uniform]\label{cor:classico}
\leavevmode
\begin{enumerate}[label=(\alph*)]
\item If $\Omega$ is finite, $\F=2^\Omega$ and $\nu=\#$ is counting measure, $\Prob$ is $\#$-proportional if and only if $\Prob(\{\omega\})=1/\#\Omega$ for all $\omega$; in that case $\Prob(A)=\#A/\#\Omega$ (Laplace's rule).
\item Let $X$ be a random variable with $\Prob(a\le X\le b)=1$, $a<b$. The law of $X$ is uniform on $[a,b]$ if and only if $\Prob(c\le X\le d)=(d-c)/(b-a)$ for all $a\le c\le d\le b$.
\end{enumerate}
\end{corollary}
\begin{proof}
(a) With $\nu=\#$, the derivative $d\Prob/d\#$ is the function $\omega\mapsto\Prob(\{\omega\})$; apply Theorem~\ref{teo:rn}.
(b) The direct implication is integration of the density $1/(b-a)$. For the converse, the class $\mathcal I=\{[c,d]: a\le c\le d\le b\}\cup\{\varnothing\}$ is closed under finite intersections (a $\pi$-system) and generates the Borel $\sigma$-algebra of $[a,b]$. The law of $X$ and the measure $\lambda/(b-a)$ restricted to $[a,b]$ are probabilities that agree on $\mathcal I$; by the uniqueness theorem for probabilities that agree on a $\pi$-system \cite[Thm.~3.3]{billingsley}, they agree on all Borel sets.
\end{proof}

Item (b) contains a logical lesson that percentage notation does not capture: equality between probability and proportion of length \emph{for all intervals} characterizes the uniform law, whereas equality \emph{on a single interval} does not in general characterize it. For instance, the equal-weight mixture of the uniform laws on $[0,\tfrac14]$ and on $[\tfrac34,1]$ gives probability $\tfrac12$ to $[0,\tfrac12]$, which is half of the length of $[0,1]$, yet it gives probability $\tfrac12$ to $[0,\tfrac14]$, which is a quarter of the length.

\subsection{The mechanism, not the composition, determines the probability}

\begin{example}[Weighted urn]\label{ex:urna}
An urn contains 10 blue and 10 white balls; the proportion of blue balls is $R_\#(\text{blue})=10/20=50\pct$. If the draw is equiprobable over the balls, $\Prob(\text{blue})=50\pct$. If, however, each blue ball has weight 2 and each white ball weight 1, and the choice is proportional to weight, then
\[
\Prob(\text{blue})=\frac{10\cdot 2}{10\cdot2+10\cdot1}=\frac23\approx 66.7\pct .
\]
The composition of the urn is the same in both cases; the selection law is not. The statement \enquote{50\pct\ of the balls are blue} is a true relational percentage relative to counting measure. For the single event \enquote{blue}, the equality $\Prob(\text{blue})=\tfrac12$ holds if and only if the two colours carry the same total weight; the individual balls may have different weights. If, in each colour, one ball has weight 2 and the other nine have weight 1, both colours have total weight 11 and $\Prob(\text{blue})=11/22=\tfrac12$. Equiprobability of the twenty balls is thus sufficient but not necessary for the value $\tfrac12$. It is necessary and sufficient for the counting rule $\Prob(B)=\#B/20$ to hold for \emph{every} set $B$ of balls, by Corollary~\ref{cor:classico}(a). In every case $\Prob$ is proportional to the weight measure $\nu_w$, since $d\Prob/d\nu_w$ is constant: the useful question is not \enquote{is it a percentage or not?}, but \enquote{a percentage of which magnitude, on which events, and why?}.
\end{example}

\begin{figure}[ht]
\centering
\begin{tikzpicture}
\begin{axis}[width=8.5cm,height=6cm,xmin=0,xmax=1,ymin=0,ymax=1,
  xlabel={$x$},ylabel={$F(x)$},
  xtick={0,0.5,1},ytick={0,0.25,0.5,1},
  legend pos=north west,legend cell align=left,grid=major,grid style={gray!20}]
\addplot[thick,domain=0:1,samples=100]{x^2};
\addlegendentry{$F(x)=x^2$ (density $2x$)}
\addplot[thick,dashed,domain=0:1]{x};
\addlegendentry{$F_U(x)=x$ (uniform)}
\addplot[only marks,mark=*,mark size=1.5pt] coordinates {(0.5,0.25) (0.5,0.5)};
\draw[dotted] (axis cs:0.5,0) -- (axis cs:0.5,0.5);
\end{axis}
\end{tikzpicture}
\caption{Distribution functions of the law with density $2x$ on $[0,1]$ and of the uniform law on $[0,1]$. The point $x=\tfrac12$ halves the length in both cases, but accumulates probability $\tfrac14$ in one and $\tfrac12$ in the other.}
\label{fig:cdf}
\end{figure}
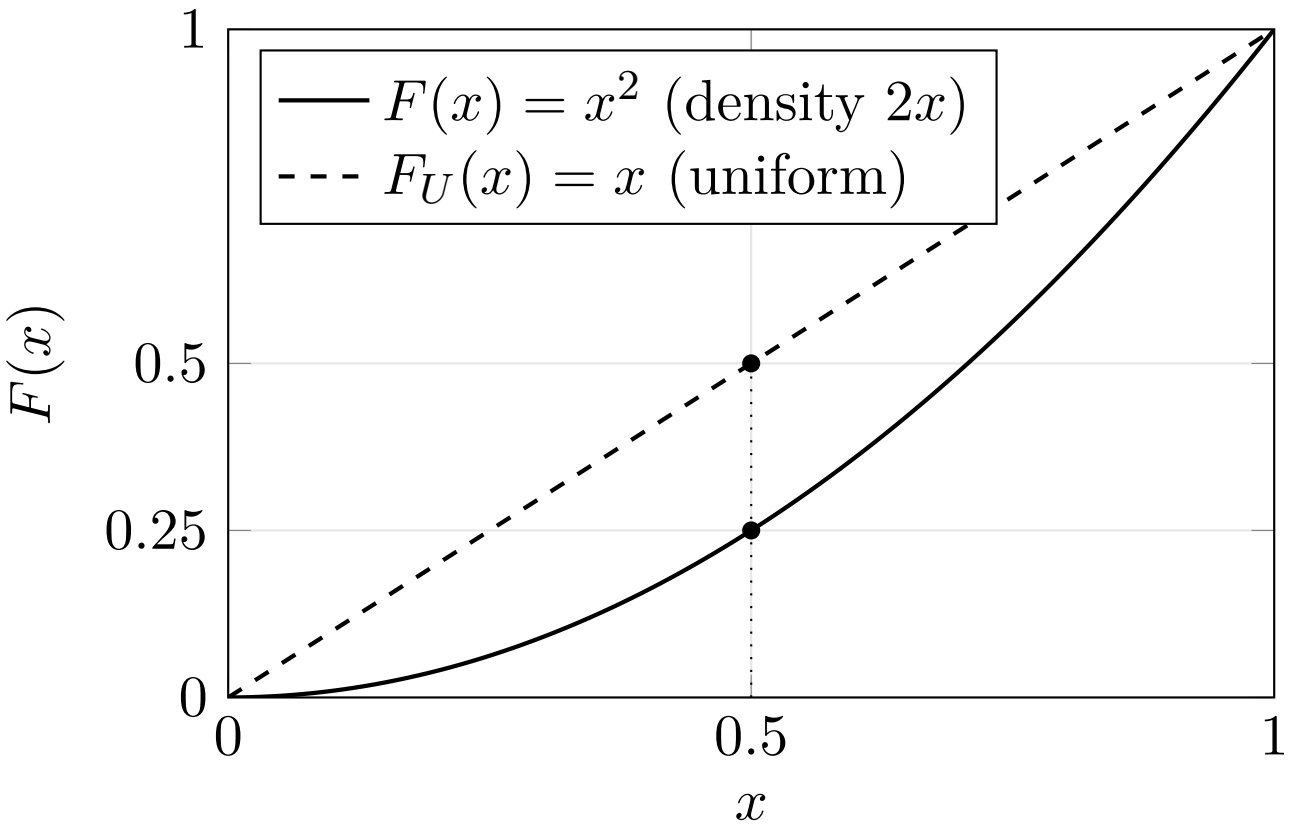

\begin{example}[Same length, different masses]\label{ex:2x}
Let $X$ have density $f(x)=2x\,\ind_{[0,1]}(x)$, so that $F(x)=x^2$ on $[0,1]$. The interval $[0,\tfrac12]$ occupies 50\pct\ of the length of the support, but $\Prob(X\le\tfrac12)=\tfrac14=25\pct$ (Figure~\ref{fig:cdf}). Partitioning $[0,1]$ into the one hundred intervals $I_1=[0,\tfrac1{100}]$ and $I_k=\big(\tfrac{k-1}{100},\tfrac{k}{100}\big]$ for $k=2,\dots,100$ gives
\[
\Prob(X\in I_k)=\frac{2k-1}{10\,000}, \qquad k=1,\dots,100,
\]
ranging from $0.01\pct$ to $1.99\pct$, although each interval represents 1\pct\ of the length. Conversely, the points $q_k=\sqrt{k/100}$ yield one hundred intervals $J_1=[0,q_1]$ and $J_k=(q_{k-1},q_k]$ for $k\ge2$, with $\Prob(X\in J_k)=1/100$ each, whose widths range from $0.1$ down to $1-\sqrt{0.99}\approx0.0050$, a ratio of about 20 to 1. Equipartition of length and equipartition of probability are different things, and Theorem~\ref{teo:rn} says exactly when they coincide: when $f$ is constant on the support.
\end{example}

\subsection{When counting measure or Lebesgue measure fails as a reference}

Theorem~\ref{teo:rn} has negative consequences for the two references most often invoked in teaching.

\begin{corollary}[Impossibilities]\label{cor:impossibilidades}
\leavevmode
\begin{enumerate}[label=(\alph*)]
\item If $\Omega$ is countably infinite and $\F=2^\Omega$, no probability measure is proportional to counting measure. In particular, there is no countably additive \enquote{equiprobable choice} of a natural number.
\item On $(\R,\B)$, no probability measure is proportional to Lebesgue measure $\lambda$. In particular, no normal, exponential or Cauchy probability is a \enquote{percentage of length} of the real line.
\item Let $\mu_C$ be the Cantor law on $[0,1]$, the law whose distribution function is the Cantor function. Then $\mu_C$ is atomless and not proportional to $\lambda|_{[0,1]}$; indeed $\mu_C(C)=1$ and $\lambda(C)=0$, where $C$ is the Cantor set.
\end{enumerate}
\end{corollary}
\begin{proof}
(a) and (b): counting measure on a countably infinite $\Omega$ and $\lambda$ on $\R$ are $\sigma$-finite with infinite total mass; apply the final part of Theorem~\ref{teo:rn}. (Directly in (a): if $\Prob(\{\omega\})=c$ for all $\omega$, countable additivity gives $\Prob(\Omega)=\sum_\omega c\in\{0,\infty\}$.)

(c) Let $B_1,B_2,\dots$ be independent Bernoulli$(\tfrac12)$ variables and $X=\sum_{n\ge1}2B_n/3^n$; the law of $X$ is $\mu_C$. Every value of $X$ has a ternary expansion with digits in $\{0,2\}$, so $X\in C$ and $\mu_C(C)=1$. For each $n$, $C$ is contained in a union of $2^n$ intervals of length $3^{-n}$, so $\lambda(C)\le(2/3)^n$ for all $n$ and $\lambda(C)=0$. Since ternary expansions with digits in $\{0,2\}$ are unique, $\Prob(X=x)\le 2^{-n}$ for every $x$ and every $n$, so $\mu_C$ has no atoms. Hence $\mu_C\not\ll\lambda$, and condition (b) of Theorem~\ref{teo:rn} fails.
\end{proof}

Impossibility is relative to the chosen reference. On $\N$, the finite measure $w(\{n\})=2^{-n}$ is a perfectly good reference, and a law proportional to it exists; on $\R$, the standard Gaussian measure plays the same role for the standard normal law. What fails in (a) and (b) is not proportionality as such, but proportionality to counting or to length, which are the references school practice usually has in mind. Likewise, singularity in (c) is singularity with respect to Lebesgue measure: relative to Lebesgue measure, the Cantor law assigns 100\pct\ of its mass to a set occupying 0\pct\ of the length, without having atoms.

\begin{example}[\enquote{50\pct\ of what?}]\label{ex:geometrica}
A fair coin is tossed independently until heads appears, and $N$ is the number of tosses. Then $\Prob(N=n)=2^{-n}$, $n\ge1$, and $\Prob(N=1)=\tfrac12=50\pct$. In the model of durations $(\N,2^\N,\Prob\circ N^{-1})$ there are infinitely many outcomes, and by Corollary~\ref{cor:impossibilidades}(a) the value $\tfrac12$ is not a uniform counting ratio in that space. In the underlying experiment, however, $\{N=1\}$ is the event \enquote{heads on the first toss}, which is one of two equiprobable cases for the first toss. Whether \enquote{one favourable case out of two} has a referent therefore depends on which sample space is used to describe the experiment. The value $\tfrac12$ does not decide the question.
\end{example}

\section{Limits of proportions}\label{sec:densidade}

A second familiar \enquote{percentage of cases} is not an instance of Definition~\ref{def:relacional} at all. For $A\subseteq\N=\{1,2,\dots\}$ and $n\ge1$, the finite proportion
\[
d_n(A)\coloneqq\frac{\#(A\cap\{1,\dots,n\})}{n}=R_{\nu_n}(A),\qquad \nu_n=\text{counting measure on }\{1,\dots,n\},
\]
is a genuine probability on $2^\N$, the uniform law on $\{1,\dots,n\}$. Its limit is a different kind of object.

\begin{definition}[Limiting proportion]\label{def:densidade}
The \emph{asymptotic density} of $A\subseteq\N$ is $d(A)\coloneqq\lim_{n\to\infty}d_n(A)$, whenever the limit exists; let $\mathcal D$ be the class of such sets \cite{niven}.
\end{definition}

The sentence \enquote{50\pct\ of the natural numbers are even} is true in the sense of Definition~\ref{def:densidade}. It is not a statement of the form $R_\nu(A)=\tfrac12$ for a fixed reference $\nu$, because counting measure on $\N$ has infinite mass.

\begin{theorem}[Asymptotic density is not a countably additive probability]\label{teo:densidade}
\leavevmode
\begin{enumerate}[label=(\alph*)]
\item $d(2\N)=\tfrac12$, and if $A,B\in\mathcal D$ are disjoint, then $A\cup B\in\mathcal D$ and $d(A\cup B)=d(A)+d(B)$.
\item $d$ is not countably additive: $d(\{n\})=0$ for every $n$, but $d(\N)=1$.
\item $\mathcal D$ is not closed under intersections; in particular it is not an algebra.
\item There is no probability measure on $(\N,2^\N)$ that agrees with $d$ on $\mathcal D$.
\end{enumerate}
\end{theorem}
\begin{proof}
(a) $\#(2\N\cap\{1,\dots,n\})=\lfloor n/2\rfloor$, and $\lfloor n/2\rfloor/n\to\tfrac12$. If $A\cap B=\varnothing$, then $d_n(A\cup B)=d_n(A)+d_n(B)$ for every $n$, and the limits add.

(b) $\#(\{m\}\cap\{1,\dots,n\})\le1$, so $d(\{m\})=0$; and $d(\N)=1$. Since $\N=\bigcup_m\{m\}$ is a disjoint union, $\sum_m d(\{m\})=0\neq1$.

(c) Split $\N$ into the consecutive blocks $E_k=[4^k,2\cdot4^k)$ and $O_k=[2\cdot4^k,4^{k+1})$, $k\ge0$. Let $A=2\N$ and let $B$ be the set of even numbers lying in some $E_k$ together with the odd numbers lying in some $O_k$.

\emph{$d(B)=\tfrac12$.} In any set of consecutive integers, the numbers of even and of odd elements each differ from half its size by at most $\tfrac12$. The interval $\{1,\dots,n\}$ is the union of the blocks it contains entirely and of at most one partial block, and it meets at most $2(\log_4 n+1)$ blocks. Summing over these blocks, $\#(B\cap\{1,\dots,n\})=\tfrac n2+O(\log n)$, so $d_n(B)\to\tfrac12$.

\emph{$d(A\cap B)$ does not exist.} The set $A\cap B$ consists of the even numbers in $\bigcup_k E_k$. The block $E_0=\{1\}$ contains no even number, and for $j\ge1$ the block $E_j$ consists of $4^j$ consecutive integers starting at an even number, hence contains $4^j/2$ even numbers. Therefore
\[
\#\big(A\cap B\cap[1,2\cdot4^k)\big)=\sum_{j=1}^{k}\frac{4^j}{2}=\frac{2(4^k-1)}{3},
\]
and the same count holds on $[1,4^{k+1})$, because no point of $A\cap B$ lies in $O_k$. Since $[1,2\cdot4^k)$ and $[1,4^{k+1})$ contain $2\cdot4^k-1$ and $4^{k+1}-1$ integers,
\[
d_{2\cdot4^k-1}(A\cap B)\to\frac13,
\qquad
d_{4^{k+1}-1}(A\cap B)\to\frac16 .
\]
Two subsequences of $d_n(A\cap B)$ have different limits, so $A\cap B\notin\mathcal D$, although $A,B\in\mathcal D$.

(d) If $\Prob$ were such a measure, countable additivity would give $\Prob(\N)=\sum_m\Prob(\{m\})=\sum_m d(\{m\})=0$, contradicting $\Prob(\N)=d(\N)=1$.
\end{proof}

\begin{remark}
The result is relative to countable additivity. In de Finetti's tradition, which admits merely finitely additive probabilities \cite{definetti}, extensions of $d$ to all subsets of $\N$ exist. One construction takes a free ultrafilter $\mathcal U$ on $\N$ and sets $m_{\mathcal U}(A)\coloneqq\lim_{\mathcal U}d_n(A)$ for every $A\subseteq\N$. The $\mathcal U$-limit exists for every bounded sequence and is linear, so $m_{\mathcal U}$ is finitely additive with $m_{\mathcal U}(\N)=1$; it coincides with the ordinary limit wherever that exists, hence with $d$ on $\mathcal D$; and by (b) it is not countably additive. Such density charges are studied systematically in the theory of finitely additive measures \cite{raorao}. Theorem~\ref{teo:densidade} is also consistent with a classical theorem of Nikodym: a setwise limit of countably additive probabilities that existed for \emph{every} subset of $\N$ would itself be countably additive, so the limit of $d_n$ must fail to exist for some sets, as in (c).
\end{remark}

Corollary~\ref{cor:impossibilidades} and Theorem~\ref{teo:densidade} concern different objects. The first is about fixed references of infinite mass, the second about limits of finite proportions. Together they show that the most familiar \enquote{percentage of cases} for an infinite population is neither a ratio $R_\nu$ for a fixed reference nor a countably additive probability, even though each finite stage $d_n$ is both.

\section{The literal reading of \enquote{per cent}}\label{sec:centesimal}

\enquote{Per cent} means \enquote{in every hundred}. The most literal reading of \enquote{$\Prob(A)=50\pct$} is therefore: the sample space can be divided into one hundred equiprobable parts, fifty of which make up $A$. This reading can be defined and tested.

\begin{definition}\label{def:centesimal}
A \emph{centesimal partition} of $(\Omega,\F,\Prob)$ is a partition $\{E_1,\dots,E_{100}\}\subseteq\F$ of $\Omega$ with $\Prob(E_i)=\tfrac1{100}$ for all $i$. An event $A$ \emph{admits a centesimal reading} if there exist a centesimal partition and $I\subseteq\{1,\dots,100\}$ such that $\Prob\big(A\,\triangle\,\bigcup_{i\in I}E_i\big)=0$; in that case necessarily $\#I=100\,\Prob(A)$.
\end{definition}

Recall that $D\in\F$ is an \emph{atom} of $\Prob$ if $\Prob(D)>0$ and every $B\in\F$ with $B\subseteq D$ satisfies $\Prob(B)\in\{0,\Prob(D)\}$; $\Prob$ is \emph{atomless} if it has no atoms.

\begin{lemma}[Sierpiński \cite{sierpinski}]\label{lem:sierpinski}
If $\Prob$ is atomless, then for every $B\in\F$ and every $t\in[0,\Prob(B)]$ there exists $C\in\F$, $C\subseteq B$, with $\Prob(C)=t$.
\end{lemma}

\begin{theorem}[Centesimal reading]\label{teo:centesimal}
\leavevmode
\begin{enumerate}[label=(\alph*)]
\item If $\Prob$ is atomless, every event $A$ with $100\,\Prob(A)\in\{0,1,\dots,100\}$ admits a centesimal reading; if $0<\Prob(A)<1$, one can take $A=\bigcup_{i\in I}E_i$ exactly.
\item If $\Prob$ has an atom $D$ with $\Prob(D)>\tfrac1{100}$, there is no centesimal partition; hence no event admits a centesimal reading.
\item If $100\,\Prob(A)\notin\Z$, $A$ admits no centesimal reading.
\end{enumerate}
\end{theorem}
\begin{proof}
(a) Let $k=100\,\Prob(A)$. If $k\ge1$, choose successively, by Lemma~\ref{lem:sierpinski}, $E_j\subseteq A\setminus(E_1\cup\dots\cup E_{j-1})$ with $\Prob(E_j)=\tfrac1{100}$, for $j=1,\dots,k-1$; this is possible because the remaining mass is $(k-j+1)/100\ge\tfrac1{100}$. Put $E_k=A\setminus(E_1\cup\dots\cup E_{k-1})$, which has mass exactly $\tfrac1{100}$. Proceed likewise in $A^c$, which has mass $(100-k)/100$, obtaining $E_{k+1},\dots,E_{100}$. If $1\le k\le 99$, the resulting family is a centesimal partition and $A=E_1\cup\dots\cup E_k$. In the extreme cases the null complement is absorbed into one block: if $k=100$, replace $E_{100}$ by $E_{100}\cup A^c$; if $k=0$, build the hundred blocks inside $A^c$, replace $E_1$ by $E_1\cup A$ and take $I=\varnothing$, so that $\Prob(A\,\triangle\,\varnothing)=\Prob(A)=0$.

(b) Suppose $\{E_1,\dots,E_{100}\}$ is a centesimal partition. Since $D=\bigcup_i(D\cap E_i)$ and $\Prob(D)>0$, there is $i$ with $\Prob(D\cap E_i)>0$; since $D$ is an atom, $\Prob(D\cap E_i)=\Prob(D)>\tfrac1{100}$. But $\Prob(D\cap E_i)\le\Prob(E_i)=\tfrac1{100}$, a contradiction.

(c) Immediate from the last sentence of Definition~\ref{def:centesimal}.
\end{proof}

\begin{remark}
The condition on atoms in (b) is sufficient for failure but not necessary. With $101$ equiprobable outcomes every atom has mass $\tfrac1{101}<\tfrac1{100}$, yet every event has probability $j/101$ for some integer $j$, and $j/101=\tfrac1{100}$ has no integer solution; so there is no centesimal partition.
\end{remark}

\begin{corollary}[Small finite models]\label{cor:escolar}
If $\Omega$ is finite with $\#\Omega<100$ and $\F=2^\Omega$, no event admits a centesimal reading in $(\Omega,\F,\Prob)$, whatever $\Prob$ is.
\end{corollary}
\begin{proof}
Some $\omega$ satisfies $\Prob(\{\omega\})\ge1/\#\Omega>\tfrac1{100}$, and $\{\omega\}$ is an atom. Apply Theorem~\ref{teo:centesimal}(b).
\end{proof}

This corollary applies to the usual finite models of a single coin toss, a die roll, and a draw from a small urn. For a fair coin modelled as $(\{\text{heads},\text{tails}\},2^\Omega,\Prob)$, writing $\Prob(\text{heads})=50\pct$ is correct, but that space has only four events, with probabilities $0$, $\tfrac12$, $\tfrac12$ and $1$, and contains no hundred equiprobable parts of anything. The conclusion depends on the representation. If the same toss is represented as \enquote{heads} $=\{U\le\tfrac12\}$ for $U$ uniform on $[0,1]$, the intervals $\big((i-1)/100,i/100\big]$ (with $0$ included in the first) form a centesimal partition, and fifty of them make up heads. A centesimal reading is thus a property of a probability space, not of an experiment or of a number.

Item (c) excludes only the centesimal reading. It does not exclude the relational one. If $U$ is uniform on $[0,1]$, then $\Prob(U\le\tfrac13)=\tfrac13$ is exactly the proportion of length of $[0,\tfrac13]$, although $\tfrac13$ is not an integer number of hundredths. Similarly, in Buffon's needle problem with needle length equal to the line spacing, under the usual model of independent uniform position and orientation, the probability $2/\pi\approx63.66\pct$ is the proportion of area of a region in the rectangle of positions and angles. In these cases the percentage $33.33\ldots\pct$ or $63.66\ldots\pct$ is a relational percentage of length or area, but not a count of hundredths.

\section{Percentage operations on probabilities}\label{sec:operacoes}

In relational use, percentages are also operators: \enquote{increase by 10\pct} means multiply by $1.1$ \cite{parker}. Applied to probabilities, this use produces a familiar ambiguity between \emph{relative} change ($p\mapsto(1+r)p$) and \emph{absolute} change measured in percentage points ($p\mapsto p+h$). A rise from $0.30$ to $0.33$ is a 10\pct\ relative increase; a rise from $0.30$ to $0.40$ is an increase of 10 percentage points. The measure structure lets us say more than \enquote{it is ambiguous}.

\begin{proposition}[Complementation]\label{prop:complemento}
Let $\Prob$ and $Q$ be probability measures on $(\Omega,\F)$ and $A\in\F$ with $p=\Prob(A)\in(0,1)$.
\begin{enumerate}[label=(\alph*)]
\item Absolute changes are antisymmetric: $Q(A)-\Prob(A)=-\big(Q(A^c)-\Prob(A^c)\big)$.
\item If $Q(A)=(1+r)\,p$, then $-1\le r\le(1-p)/p$ and $Q(A^c)=(1-s)(1-p)$ with $s=\dfrac{rp}{1-p}$. For $r\neq0$, $s=r$ if and only if $p=\tfrac12$.
\item For $r\neq0$, there is no probability measure $Q$ with $Q(B)=(1+r)\Prob(B)$ for all $B\in\F$; for $h\neq0$, there is none with $Q(B)=\Prob(B)+h$ for all $B\in\F$.
\item If moreover $0<Q(A)<1$, odds ratios are reciprocal: with $\theta=\dfrac{Q(A)/Q(A^c)}{\Prob(A)/\Prob(A^c)}\in(0,\infty)$, the corresponding ratio for $A^c$ is $1/\theta$.
\end{enumerate}
\end{proposition}
\begin{proof}
(a) and (b) follow from $Q(A^c)=1-Q(A)$ and $\Prob(A^c)=1-p$: $Q(A^c)=1-p-rp=(1-p)\big(1-\tfrac{rp}{1-p}\big)$, and $\tfrac{rp}{1-p}=r$ with $r\ne0$ is equivalent to $p=1-p$. The bounds on $r$ follow from $0\le Q(A)\le1$. (c) Taking $B=\Omega$ gives $Q(\Omega)=1+r\neq1$; taking $B=\varnothing$ gives $Q(\varnothing)=h\neq0$. (d) The hypothesis makes $Q(A)/Q(A^c)$ positive and finite, so $\theta\in(0,\infty)$; the odds of $A^c$ are the reciprocals of the odds of $A$ under both $\Prob$ and $Q$, and substitution gives $1/\theta$.
\end{proof}

\begin{example}\label{ex:90-99}
If $\Prob(A)=0.90$ and $Q(A)=0.99$, the event $A$ underwent a relative increase of 10\pct\ and an absolute increase of 9 percentage points; its complement went from $0.10$ to $0.01$, a relative decrease of 90\pct\ and an absolute decrease of 9 percentage points. The odds ratio is $11$ for $A$ and $1/11$ for $A^c$. The same change of model is described as \enquote{$+10\pct$} or \enquote{$-90\pct$} depending on which event one chooses to name.
\end{example}

Item (c) shows that neither relative nor absolute changes extend to a uniform operation on the whole $\sigma$-algebra; taken alone, it does not favour either description. The difference lies in items (a), (b) and (d). Absolute changes are antisymmetric and odds ratios are reciprocal under complementation, so their size does not depend on which of $A$ and $A^c$ is named. Relative changes transform by the exact formula in (b), whose size depends on $p$ and equals that of the original change only when $p=\tfrac12$. This gives a structural reason to report both the absolute and the relative change, and to state which event the relative change refers to.

\section{Probability, frequency and coverage}\label{sec:frequencia}

Two further identifications are encouraged by coinciding percentage values. The first is between probability and frequency. If $Y_1,\dots,Y_N$ are i.i.d.\ Bernoulli$(p)$, the relative frequency $\hat p_N=N^{-1}\sum_j Y_j$ is a random variable with $\mathbb E\hat p_N=p$ and $\operatorname{Var}\hat p_N=p(1-p)/N$, and $\hat p_N\to p$ almost surely by the strong law of large numbers. For $0<p<1$ and finite $N$, however, the equality $\hat p_N=p$ is not guaranteed: it has probability strictly less than one, and probability zero unless $Np$ is an integer. (For $p\in\{0,1\}$ it holds almost surely.) The fact that both may be written as \enquote{25\pct} in a particular realization does not equate a model parameter with a statistic.

The second is between the coverage probability of a procedure and the count of coverages. For $X_1,\dots,X_n$ i.i.d.\ $N(\mu,\sigma^2)$ with known $\sigma>0$, the interval $I(\mathbf X)=\big[\bar X- z_{0.975}\,\sigma/\sqrt n,\ \bar X+ z_{0.975}\,\sigma/\sqrt n\big]$ satisfies $\Prob_\mu\{\mu\in I(\mathbf X)\}=0.95$ for every $\mu$ \cite{casella}. Over $N$ independent repetitions, the number of coverages $S_N$ is Binomial$(N,0.95)$; for $N=100$, $\mathbb E S_{100}=95$, but $\Prob(S_{100}=95)=\binom{100}{95}(0.95)^{95}(0.05)^5\approx0.180$. The claim that exactly 95 of 100 intervals cover $\mu$ is a claim about the count $S_{100}$, and it is false with probability about $0.82$.

This is a different matter from the centesimal reading of \S\ref{sec:centesimal}. Since the law of a normal sample is atomless, the coverage event, of probability $0.95$, does admit a centesimal partition by Theorem~\ref{teo:centesimal}(a). A partition of one sample space into one hundred equiprobable events says nothing about how many of one hundred independent repetitions fall in a given event. Moreover, once an interval is observed, the coverage probability of the procedure is not, in the frequentist framework, the probability that $\mu$ lies in that specific interval; this confusion is well documented \cite{hoekstra}.

\section{Implications for teaching}\label{sec:ensino}

\subsection{Conceptual order and writing recommendations}

The results suggest an order of exposition that follows the logical dependence of the objects: (1) specify $\Omega$ and the events; (2) specify the random mechanism, that is, the law $\Prob$; (3) compute $\Prob(A)$; (4) only then choose how to write the value, and, if a part--whole reading is intended, state the reference and the space in which the parts are taken. We derive the following recommendations. R1 is a didactic choice of the authors rather than a consequence of the theorems; R2--R6 are grounded in the results above.
\begin{enumerate}[label=\textbf{R\arabic*.},leftmargin=2.5em]
\item In contexts of definition and proof, write $\Prob(A)=\tfrac12$ or $0.5$. When the percentage form is used, let it accompany the value rather than replace it: \enquote{$\Prob(A)=0.5$ (50\pct)}.
\item Do not justify a probability by \enquote{$x\pct$ of the cases}, \enquote{$x\pct$ of the length} or \enquote{$x\pct$ of the balls} without stating the hypothesis that links $\Prob$ to that reference: constant $d\Prob/d\nu$ if the reading is meant for every event (Theorem~\ref{teo:rn}), or the weaker condition actually used if it concerns a single event (Example~\ref{ex:urna}).
\item When comparing probabilities, distinguish percentage points from relative change, report both where possible, and name the event to which a relative change refers (Proposition~\ref{prop:complemento}).
\item For single-event probabilities, state the event being forecast, the model, and, where relevant, the class of situations used as reference \cite{gigerenzer2005,hajek}.
\item Before reading a percentage as \enquote{so many parts in a hundred}, state the sample space in which the parts are taken (\S\ref{sec:centesimal}); distinguish this from a count in repeated trials (\S\ref{sec:frequencia}).
\item Use non-uniform, infinite and continuous examples early on, so that Laplace's rule appears as a special case rather than as a definition \cite{batanero2005}.
\end{enumerate}

\subsection{A framework for analysing statements}

Table~\ref{tab:quadro} organizes the preceding distinctions into questions that can be put to a probabilistic statement. The framework is a heuristic instrument; its use as a research instrument would require operational definitions, coding examples and an inter-rater agreement study.

\begin{table}[ht]
\centering
\small
\caption{Dimensions for analysing probabilistic statements.}
\label{tab:quadro}
\begin{tabularx}{\textwidth}{@{}l X X@{}}
\toprule
Dimension & Guiding question & Examples \\
\midrule
Type of object & Is it a measure, a value of a measure, a statistic or a physical magnitude? & $\Prob$; $\Prob(A)$; $\hat p_N$; length \\
Reference magnitude & If there is a part--whole reading, what is $\nu$? Was it fixed independently of $\Prob$? & counting; Lebesgue; weights; time; area \\
Bridging condition & Which hypothesis makes $\Prob=R_\nu$ on all events, or on the event at hand? & equiprobability; constant density; equal total weights \\
Limit or ratio & Is the proportion a ratio for a fixed finite reference, or a limit of finite ratios? & $R_\nu$; asymptotic density \\
Centesimal reading & In which sample space? Does it contain one hundred equiprobable parts, and is $100\,\Prob(A)$ an integer? & coin as $\{\text{H},\text{T}\}$: no; coin as $\{U\le\frac12\}$: yes \\
Status & Model quantity, random variable or observed value? & $p$; $\hat p_N$ before and after data collection; $S_{100}$ \\
Change & Absolute (percentage points) or relative, and relative to which event? & $0.30\to0.40$ vs.\ $0.30\to0.33$ \\
\bottomrule
\end{tabularx}
\end{table}

\subsection{Tasks for teacher education}

The tasks below derive from the results and are intended for pre-service or in-service teacher education. Their effectiveness has not been evaluated in this essay. Each task separates the three questions of the introduction, so that two different answers to the same task can indicate which question a participant is answering: the value of the probability, the reference of which it is a proportion, or the space in which it is divided into hundredths.

\paragraph{Task 1: fifty percent of what?} For a fair coin modelled as $\{\text{heads},\text{tails}\}$, ask: \enquote{50\pct\ of what?}. Then ask participants to try to build one hundred disjoint equiprobable events in that model and to explain, using Corollary~\ref{cor:escolar}, why the attempt fails. Next, represent the same toss as \enquote{heads} $=\{U\le\tfrac12\}$ with $U$ uniform on $[0,1]$, build the hundred events, and discuss what has changed: the sample space, not the probability.

\paragraph{Task 2: same number, different magnitudes.} Present: (i) $\Prob(A)=0.25$; (ii) a subinterval occupies 25\pct\ of the length of the support; (iii) the event occurred 25 times in one hundred trials. Ask participants to identify the magnitude behind each value, what is defined in the model and what was observed, and which hypotheses would link the three.

\paragraph{Task 3: same length, different masses.} Let $U$ be uniform on $[0,1]$, and let $X$ have density $2x$ on $[0,1]$. Compare their probabilities of falling in $[0,\tfrac12]$, and build, for $X$, one hundred intervals of probability $0.01$ each (Example~\ref{ex:2x}).

\paragraph{Task 4: a percentage that is not a probability.} Discuss the sentence \enquote{half of the natural numbers are even} and the question \enquote{what is the probability that a natural number chosen at random is even?}. Show, using Corollary~\ref{cor:impossibilidades}(a), that no countably additive uniform choice on $\N$ exists, and, using Theorem~\ref{teo:densidade}, that the limiting proportion that makes the first sentence true is not countably additive.

\paragraph{Task 5: plus 10\pct\ or minus 90\pct?} Starting from $\Prob(A)=0.90\to0.99$, ask for the change in $A$ and in $A^c$ in percentage points, in relative terms and as an odds ratio, and discuss which description should appear in a news report.

\paragraph{Task 6: coverage is not a count.} In 100 independent repetitions, must exactly 95 of the intervals produced by a 95\pct\ confidence procedure cover the true parameter? Answer using $S_{100}\sim\mathrm{Binomial}(100,0.95)$, and contrast the answer with the existence of a centesimal partition of the coverage event in a single repetition.

\subsection{Research agenda}

The thesis of this essay does not depend on data, but it suggests empirical questions. (i) Descriptive: how often do textbooks and examinations justify probabilities by part--whole readings without stating the hypothesis of equiprobability or uniformity, or without naming the sample space? Textbook studies such as \cite{batanero2025}, which analyses Spanish secondary textbooks, provide methodological models; claims about other countries, examinations or public communication require their own data. (ii) Interpretive: what readings do students and teachers give to \enquote{50\pct} for a coin, for a geometric model and for an infinite model? (iii) Comparative: in an experimental design, separate the effect of notation (decimal or percentage) from the effect of making the reference magnitude and the sample space explicit. Our working hypothesis is that the decisive factor is making the model explicit rather than the symbol; this must be tested.

\section{Conclusion}

The equality $\Prob(A)=0.5=50\pct$ is true, and this essay does not dispute it. What it examines is the inference, common in teaching, that the probability therefore \emph{is} a percentage of some whole. Because every probability is a proportion of its own mass (Proposition~\ref{prop:trivial}), that inference has content only when the whole is specified beforehand, and then it splits into three questions with different answers.

The first is the value of $\Prob(A)$, which can be written in decimal, fractional or percentage notation without loss. The second is the reference of which that value is a proportion. For a reference fixed in advance and of finite positive mass, proportionality on every event holds exactly when the density of the law with respect to it is constant (Theorem~\ref{teo:rn}); agreement on a single event is much weaker (Proposition~\ref{prop:pontual}, Example~\ref{ex:urna}); counting measure on an infinite countable set and Lebesgue measure on the line admit no proportional probability (Corollary~\ref{cor:impossibilidades}); and limits of finite proportions, such as the density of the natural numbers, are not countably additive probabilities (Theorem~\ref{teo:densidade}). The third is the sample space in which the event can be divided into equiprobable hundredths. This requires $100\,\Prob(A)\in\Z$ and a space without large atoms, and it depends on how the experiment is represented: it fails for the two-point model of a coin and holds for the same coin represented by a uniform variable (Theorem~\ref{teo:centesimal}, Corollary~\ref{cor:escolar}). Finally, relative changes of probabilities depend on which of an event and its complement is named, unlike absolute changes and odds ratios (Proposition~\ref{prop:complemento}).

The didactic consequence is that the measure should be taught as a measure, with its space, its law and its hypotheses, before the notation of its values is chosen. The $\%$ sign may continue to be used. What it cannot do is answer, by itself, the questions \enquote{a percentage of what?} and \enquote{in which model?}.


\begin{thebibliography}{99}\small

\bibitem{batanero2005}
C.~Batanero. Significados de la probabilidad en la educación secundaria. \emph{Revista Latinoamericana de Investigación en Matemática Educativa}, 8(3):247--263, 2005.

\bibitem{batanero2016}
C.~Batanero, E.~J. Chernoff, J.~Engel, H.~S. Lee, and E.~Sánchez. \emph{Research on Teaching and Learning Probability}. Springer, Cham, 2016. \url{https://doi.org/10.1007/978-3-319-31625-3}.

\bibitem{batanero2025}
C.~Batanero, M.~Elgueda-Ibarra, and M.~M. Gea. Probabilistic language in Spanish secondary textbooks. \emph{Education Sciences}, 15(8):979, 2025. \url{https://doi.org/10.3390/educsci15080979}.

\bibitem{raorao}
K.~P.~S. Bhaskara Rao and M.~Bhaskara Rao. \emph{Theory of Charges: A Study of Finitely Additive Measures}. Academic Press, London, 1983.

\bibitem{bipm}
Bureau International des Poids et Mesures. \emph{The International System of Units (SI)}. 9th ed., BIPM, Sèvres, 2019.

\bibitem{billingsley}
P.~Billingsley. \emph{Probability and Measure}. 3rd ed., Wiley, New York, 1995.

\bibitem{casella}
G.~Casella and R.~L. Berger. \emph{Statistical Inference}. 2nd ed., Duxbury, Pacific Grove, 2002.

\bibitem{definetti}
B.~de Finetti. \emph{Theory of Probability}, vol.~1. Wiley, London, 1974.

\bibitem{duval}
R.~Duval. A cognitive analysis of problems of comprehension in a learning of mathematics. \emph{Educational Studies in Mathematics}, 61:103--131, 2006. \url{https://doi.org/10.1007/s10649-006-0400-z}.

\bibitem{frege}
G.~Frege. Über Sinn und Bedeutung. \emph{Zeitschrift für Philosophie und philosophische Kritik}, 100:25--50, 1892.

\bibitem{gigerenzer2005}
G.~Gigerenzer, R.~Hertwig, E.~van den Broek, B.~Fasolo, and K.~V. Katsikopoulos. \enquote{A 30\% chance of rain tomorrow}: how does the public understand probabilistic weather forecasts? \emph{Risk Analysis}, 25(3):623--629, 2005. \url{https://doi.org/10.1111/j.1539-6924.2005.00608.x}.

\bibitem{hajek}
A.~Hájek. The reference class problem is your problem too. \emph{Synthese}, 156(3):563--585, 2007.

\bibitem{hoekstra}
R.~Hoekstra, R.~D. Morey, J.~N. Rouder, and E.-J. Wagenmakers. Robust misinterpretation of confidence intervals. \emph{Psychonomic Bulletin \& Review}, 21(5):1157--1164, 2014. \url{https://doi.org/10.3758/s13423-013-0572-3}.

\bibitem{kolmogorov}
A.~N. Kolmogorov. \emph{Foundations of the Theory of Probability}. 2nd English ed., Chelsea, New York, 1956.

\bibitem{niven}
I.~Niven. The asymptotic density of sequences. \emph{Bulletin of the American Mathematical Society}, 57:420--434, 1951.

\bibitem{parker}
M.~Parker and G.~Leinhardt. Percent: a privileged proportion. \emph{Review of Educational Research}, 65(4):421--481, 1995.

\bibitem{ryle}
G.~Ryle. \emph{The Concept of Mind}. Hutchinson, London, 1949.

\bibitem{sierpinski}
W.~Sierpiński. Sur les fonctions d'ensemble additives et continues. \emph{Fundamenta Mathematicae}, 3:240--246, 1922.

\bibitem{nist811}
A.~Thompson and B.~N. Taylor. \emph{Guide for the Use of the International System of Units (SI)}. NIST Special Publication 811, NIST, Gaithersburg, 2008.

\end{thebibliography}
\end{document}